\documentclass[conference]{IEEEtran}
\IEEEoverridecommandlockouts

\newcommand{\blind}{} \blind

\usepackage{cite}
\usepackage{amsmath,amssymb,amsfonts}
\usepackage{algorithmic}
\usepackage{graphicx}
\usepackage{textcomp}
\usepackage{xcolor}
\usepackage[a4paper, total={184mm,239mm}]{geometry}
\def\BibTeX{{\rm B\kern-.05em{\sc i\kern-.025em b}\kern-.08em
    T\kern-.1667em\lower.7ex\hbox{E}\kern-.125emX}}

\usepackage[acronym]{glossaries}
\usepackage{booktabs}
\usepackage{listings}
\usepackage{booktabs}
\usepackage{multirow}
\usepackage{amsmath}
\usepackage{amssymb}
\usepackage{colortbl}
\usepackage{tabularx}
\usepackage{array}
\usepackage{makecell}
\usepackage[table]{xcolor}
\usepackage{url}
\usepackage{threeparttable} 

\definecolor{clgay}{rgb}{0.95,0.95,0.95}

\usepackage{pifont}

\usepackage{siunitx}
\DeclareSIUnit{\gateequivalent}{GE}

\usepackage{tikz}
\definecolor{ethblue}{HTML}{215CAF}
\definecolor{ethred}{HTML}{B7352D}
\definecolor{ethgreen}{HTML}{627313}
\definecolor{ethpetrol}{HTML}{007894}
\definecolor{ethbronze}{HTML}{8E6713}
\definecolor{ethpurple}{HTML}{A7117A}

\newcommand*\circledletter[2][blue]{%
  \tikz[baseline=(char.base)]{
    \node[
      shape=circle,
      fill=#1,
      text=white,
      inner sep=0.8pt
    ] (char) {#2};}}

\newcommand*\circled[1]{\tikz[baseline=(char.base)]{
            \node[shape=circle,draw,inner sep=1pt] (char) {#1};}}
\begin{document}

\title{Elements to Blocks: Extending RISC-V Vector Memory Operations for Efficient Indexed-Block Accesses\\
    \vspace{-0.5em}
\thanks{This work is supported by the ETH Future Computing Laboratory (EFCL).}

}

\author{
\IEEEauthorblockN{
Bowen Wang\textsuperscript{*},
Diyou Shen\textsuperscript{*},
Chi Zhang\textsuperscript{*},
Angelo Garofalo\textsuperscript{*\textdagger},
Luca Benini\textsuperscript{*\textdagger}
}

\IEEEauthorblockA{
\textsuperscript{*}IIS, ETH Zürich, Switzerland;
\textsuperscript{\textdagger}DEI, Università di Bologna, Italy
}

\IEEEauthorblockA{
\{bowwang, dishen, chizhang, lbenini\}@iis.ee.ethz.ch,
angelo.garofalo@unibo.it
}
}

\newacronym{ML}{ML}{Machine Learning}
\newacronym{LLM}{LLM}{Large Language Model}
\newacronym{GNN}{GNN}{Graph Neural Network}

\newacronym{RVV}{RVV}{RISC-V Vector}
\newacronym{VLSU}{VLSU}{vector load/store unit}
\newacronym{VFU}{VFU}{vector function unit}
\newacronym{VRF}{VRF}{vector register file}
\newacronym{VAU}{VAU}{vector arithmetic unit}
\newacronym{ISA}{ISA}{Instruction Set Architecture}
\newacronym{SPM}{SPM}{Scratchpad Memory}
\newacronym{CC}{CC}{Core Complex}

\newacronym{SoA}{SoA}{Structure-of-Arrays}
\newacronym{AoS}{AoS}{Array-of-Structures}

\newacronym{PnR}{PnR}{Place-and-Route}

\maketitle

\begin{abstract}
Indexed-block accesses, where each index identifies a contiguous sequence of elements in memory rather than a single element, arise in data-intensive workloads such as graph processing and \gls{LLM} inference employing contextual sparsity and vector quantization.
Efficient support for this access pattern requires block-granular indexed addressing with contiguous transfers across configurable block lengths. However, memory operations in vector ISAs, including Arm SVE, Intel AVX2, and \gls{RVV}, are not tailored to this access pattern: existing element-wise indexed operations fail to exploit intra-block contiguity, repeated contiguous accesses incur per-block address-generation overhead, and indexed-segment operations impose restrictive segment sizes and register layouts. 

Leveraging RVV's extensibility, we propose \textit{indexed-block} memory operations that transfer blocks of contiguous elements with configurable length between indexed memory locations and consecutive regions of a vector register group. To support the extension, we implement a block-aware \gls{VLSU} and compare indexed-block operations against optimized kernels that emulate the same access pattern using conventional \gls{RVV} memory instructions. By sweeping block length, memory bandwidth and access latency, we identify the operating regimes in which indexed-block operations provide performance benefits and expose the microarchitectural factors that limit their gains.
We integrate the extension into two open-source \gls{RVV} processors spanning compact and scalable high-performance designs, and evaluate representative indexed-block workloads, achieving $1.22$--$8.32\times$ speedup over optimized \gls{RVV} baselines using conventional memory instructions. Implemented in TSMC \SI{7}{\nano\meter} technology, the extension incurs \SIrange{2.40}{3.96}{\percent} vector-unit area overhead without introducing a new critical timing path, while improving energy efficiency by $1.06$--$7.50\times$.
\end{abstract}


\glsresetall

\section{Introduction}

Modern workloads increasingly rely on sparse and index-based data organizations to represent irregular computational structure\cite{GAPsuite, Graph500, hpc_1, hpc_2, hpc_3, dict_1, dict_2, dlrm_1}. Rather than maintaining a direct correspondence between logical data positions and stored values, the data structure is encoded through indices that reference entries in memory. This indirection makes index-driven memory operations a critical component to overall efficiency.

\begin{figure}[!t]
  \centering
  \includegraphics[width=\linewidth]{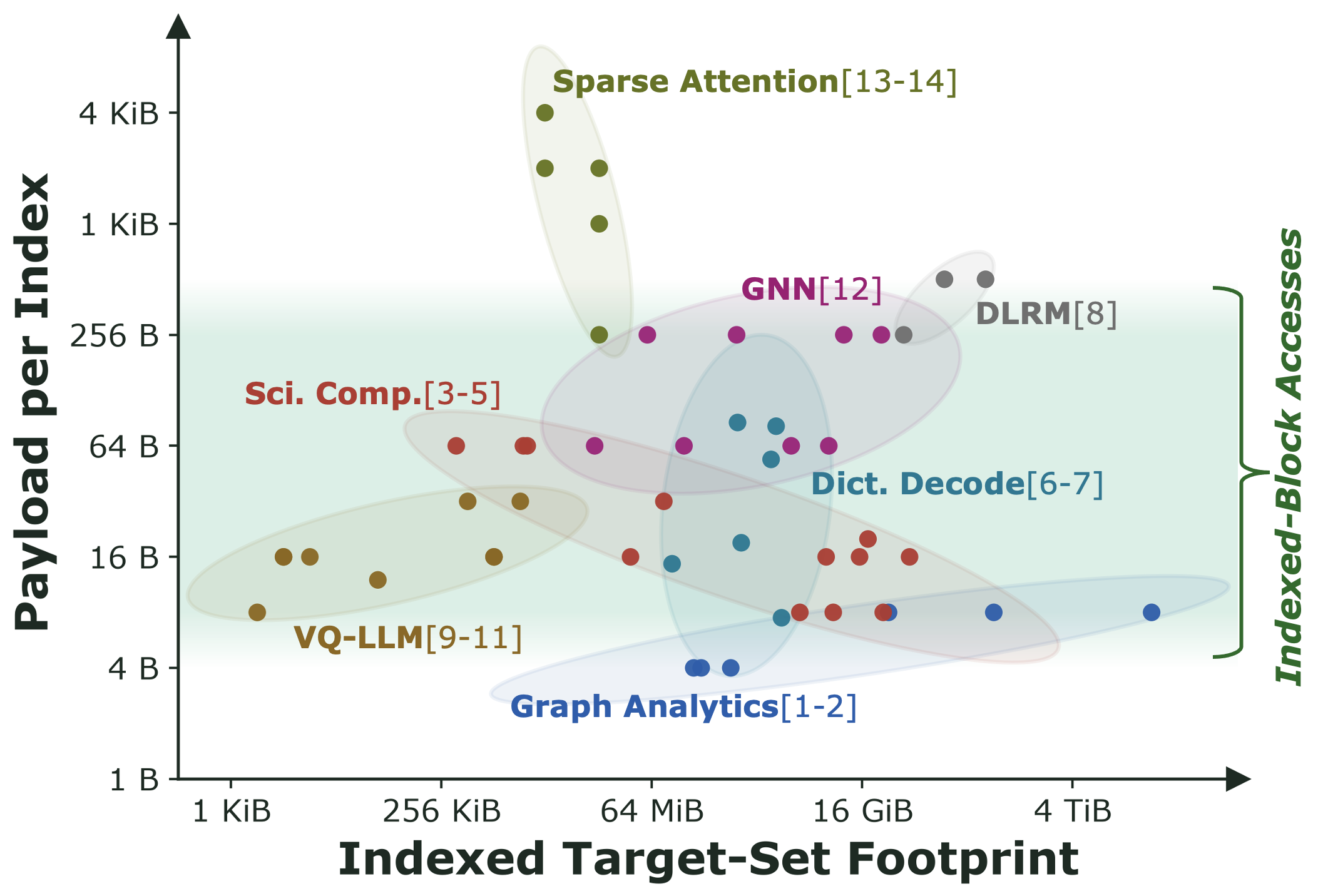}
  \vspace{-2em}
  \caption{Indexed-access characteristics across representative workloads. The payload per index determines access granularity, while the indexed target-set footprint captures the memory region addressed through indirection.}
  \label{fig:index_regime}
  \vspace{-1.5em}
\end{figure}

Crucially, index-driven accesses vary widely in both scale and granularity. For instance, in vector-quantized \gls{LLM} inference, an index selects a short codebook entry to reconstruct weight matrices\cite{aqlm, vptq, vanbaalen-gptvq}; in \glspl{GNN}, a neighbor index retrieves an entire node feature vector\cite{gnn_1}; and at larger granularity, sparse-attention mechanisms select entire key–value entries from the KV cache\cite{sparse_att_1, sparse_att_2}. Consequently, the payload per index ranges from a few bytes to several kilobytes, while indexed target sets span from kilobytes to terabytes. Fig.~\ref{fig:index_regime} captures these two dimensions. The target-set footprint primarily impacts locality and memory-system behavior, whereas payload granularity determines how an indexed access should be exposed by the \gls{ISA}. This work focuses on the latter dimension.

In vector processors, existing \gls{ISA} abstractions primarily address the two ends of this granularity spectrum. At the fine-grained end, indexed gather/scatter operations associate each index with a single data element\cite{rvv_spec, wang2026roofline}. At the coarse-grained end, once an index resolves to the base of a sufficiently large contiguous region, regular vector loads and stores can transfer the data efficiently, amortizing instruction and address-generation overhead. Between these ends lies an \textit{indexed-block regime}, where each index selects a short contiguous block. Such accesses map poorly to existing \gls{ISA} abstractions: element-wise gathers do not exploit within-block contiguity, while repeated short contiguous accesses require separate address generation for each block.

The indexed-block gap has motivated block-oriented memory support in recent architectures. 
Arm SVE2.1~\cite{arm_sve2p1} extends gather/scatter operations to 128-bit transfers, preserving short contiguous payloads but fixing the block granularity.
NVIDIA Blackwell\cite{nvidia2025blackwelltc} extends Tensor Memory Accelerator (TMA) to access four noncontiguous rows of a 2D tensor through shared memory.
DARE~\cite{yang2026dare} provides the closest semantic match to our approach, but realizes indexed-block transfers through matrix-register state and requires precomputed per-row addresses.
Table~\ref{tab:related} summarizes these mechanisms.
Existing approaches either fix the indexed payload granularity or rely on specialized architectural state, leaving variable-granularity indexed-block access unsupported in conventional vector ISAs.


\definecolor{lightred}{RGB}{252,228,228}
\definecolor{lightgreen}{RGB}{226,239,218}
\definecolor{lightyellow}{RGB}{255,242,204}

\newcommand{\cmark}{\ding{51}}
\newcommand{\xmark}{\ding{55}}

\newcommand{\cfgcell}{\cellcolor{lightgreen}\textbf{Cfg.}}
\newcommand{\fixcell}{\cellcolor{lightred}\textbf{Fix.}}
\newcommand{\aoscell}{\cellcolor{lightgreen}\textbf{AoS}}
\newcommand{\soacell}{\cellcolor{lightred}\textbf{SoA}}

\renewcommand\theadfont{\bfseries}
\renewcommand\theadalign{cc}
\renewcommand\theadgape{}

\begin{table}[t]
\centering
\scriptsize
\setlength{\tabcolsep}{2.5pt}
\renewcommand{\arraystretch}{1.15}

\begin{threeparttable}

\caption{Architectural support for indexed-block accesses.}
\vspace{-1em}
\label{tab:related}

\begin{tabular}{
    >{\raggedright\arraybackslash}m{2.50cm}
    >{\centering\arraybackslash}m{1.10cm}
    >{\centering\arraybackslash}m{1.45cm}
    >{\centering\arraybackslash}m{0.90cm}
    >{\centering\arraybackslash}m{0.90cm}
    >{\centering\arraybackslash}m{0.90cm}
}

\toprule

& & &
\multicolumn{3}{c}{\textbf{Indexed-Block Semantics}}
\\[-0.4ex]

\cmidrule(lr){4-6}

\textbf{\rule{0pt}{2.4ex}Design} &
\makecell[c]{\textbf{Arch.}\\\textbf{State}\tnote{a}} &
\textbf{Addressing} &
\textbf{Layout} &
\makecell[c]{\textbf{Block}\\\textbf{Gran.}} &
\textbf{\#Blocks}
\\

\specialrule{\lightrulewidth}{0.5pt}{0.5pt}

\textbf{RVV Segment Op.}~\cite{rvv_spec} &
Vector RF &
Byte Off. &
\soacell &
\cfgcell &
\cfgcell
\\

\specialrule{\lightrulewidth}{0.5pt}{0.5pt}

\textbf{Arm SVE2.1}~\cite{arm_sve2p1} &
Vector RF &
Byte Off. &
\aoscell &
\fixcell &
\cfgcell
\\

\specialrule{\lightrulewidth}{0.5pt}{0.5pt}

\textbf{NVIDIA PTX}~\cite{nvidia2025blackwelltc} &
SMEM &
Coord. &
\aoscell &
\cfgcell &
\fixcell
\\

\specialrule{\lightrulewidth}{0.5pt}{0.5pt}

\textbf{DARE}~\cite{yang2026dare} &
Matrix RF &
Row Addr. &
\aoscell &
\cfgcell &
\cfgcell
\\

\specialrule{\lightrulewidth}{0.5pt}{0.5pt}

\textbf{Ours} &
\textbf{Vector RF} &
\textbf{Block Index} &
\aoscell &
\cfgcell &
\cfgcell
\\

\bottomrule

\end{tabular}

\vspace{-0.35em}

\begin{tablenotes}[flushleft]
\scriptsize
\item[a] Arch. State denotes the programmer-visible state targeted by the
transfer; SMEM denotes shared memory.
\end{tablenotes}

\end{threeparttable}

\vspace{-2.0em}
\end{table}

Existing \gls{RVV} indexed memory operations are element-oriented, while indexed segment operations distribute the retrieved record across separate vector register groups\cite{rvv_spec}. We address this gap by introducing vector \textit{indexed-block} memory operations, an \gls{RVV} extension that elevates indexed access from elements to blocks: each index addresses a contiguous block of vector elements in memory, with successive blocks transferred to or from consecutive regions of a vector register group. The contributions of this work are:
\begin{itemize}
\item We define an RVV extension for vector indexed-block memory operations and develop a block-aware \gls{VLSU} microarchitecture. We characterize the impacts of block granularity, memory bandwidth, access latency, and key microarchitectural parameters.



\item We integrate the extension into two different open-source \gls{RVV} processors, Spatz\cite{spatz} and Ara\cite{ara}, and evaluate representative workloads spanning \gls{ML}, scientific computing, and data processing, achieving up to $8.32\times$ speedup over optimized \gls{RVV} baselines.

\item We implement both extended processors using a complete place-and-route flow in the TSMC 7nm technology node. The extension incurs minimal \SIrange{2.40}{3.96}{\percent} area overhead at the vector processing unit level, preserves the \SI{1}{\giga\hertz} target frequency, and improves energy efficiency by up to $7.50\times$.
\end{itemize}

\section{Background}
\label{sec:background}

\subsection{Indexed-Block Accesses}
\label{sec:bg_workloads}

A diverse range of data-intensive workloads combine memory indirection with contiguous data movement. Across successive indices, the selected entries are noncontiguous over the underlying target set, while each selected entry comprises a contiguous sequence of data elements.

\begin{figure}[ht!]
  \centering
  \includegraphics[width=0.95\linewidth]{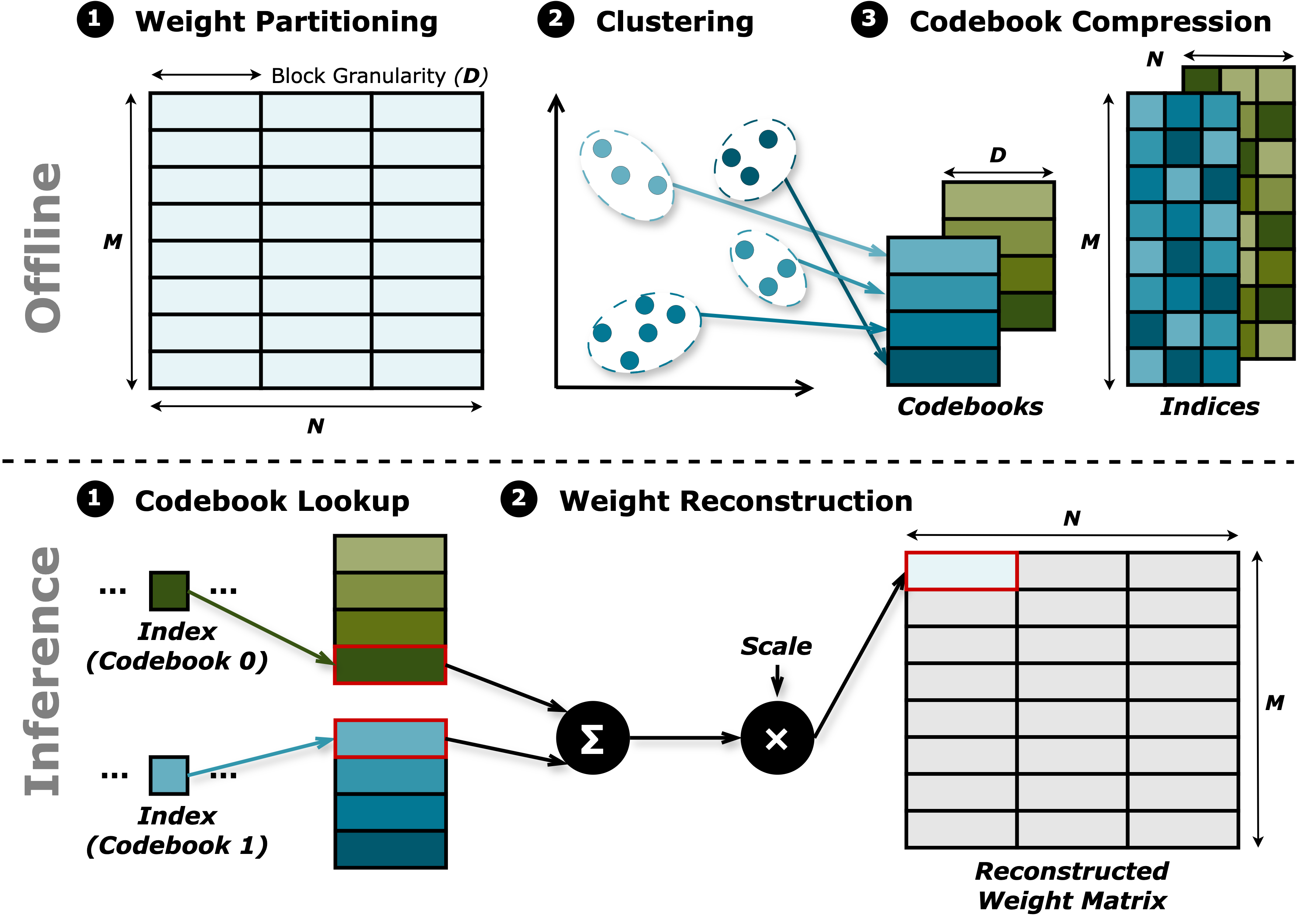}
  \vspace{-1em}
  \caption{Vector-quantized weight reconstruction as an indexed-block access. The weight matrix is partitioned into $D$-element blocks and represented by codebook indices.}
  \vspace{-1em}
  \label{fig:vq}
\end{figure}

Vector-quantized \gls{LLM} inference provides a representative example. As shown in Fig.~\ref{fig:vq}, the weight matrix is partitioned into $D$-element blocks and represented by indices into learned codebooks~\cite{aqlm,vptq}. During inference, the compressed index stream is traversed as the weight matrix is consumed. Each index selects a contiguous $D$-element codeword, which forms the payload used to reconstruct the corresponding weight block. The indexed payload is therefore an entire codeword rather than an individual element. 
The same patterns appear in embedding lookups~\cite{dlrm_1}, \gls{GNN} aggregation~\cite{gnn_1}, sparse attention~\cite{sparse_att_1,sparse_att_2}, scientific-computing and data-processing workloads~\cite{gromacs,db_0}. 
We refer to this combination of indexed selection and intra-block contiguity as an \emph{indexed-block access}.


\begin{figure*}[ht!]
  \centering
  \vspace{-3.5em}
  \includegraphics[width=\linewidth]{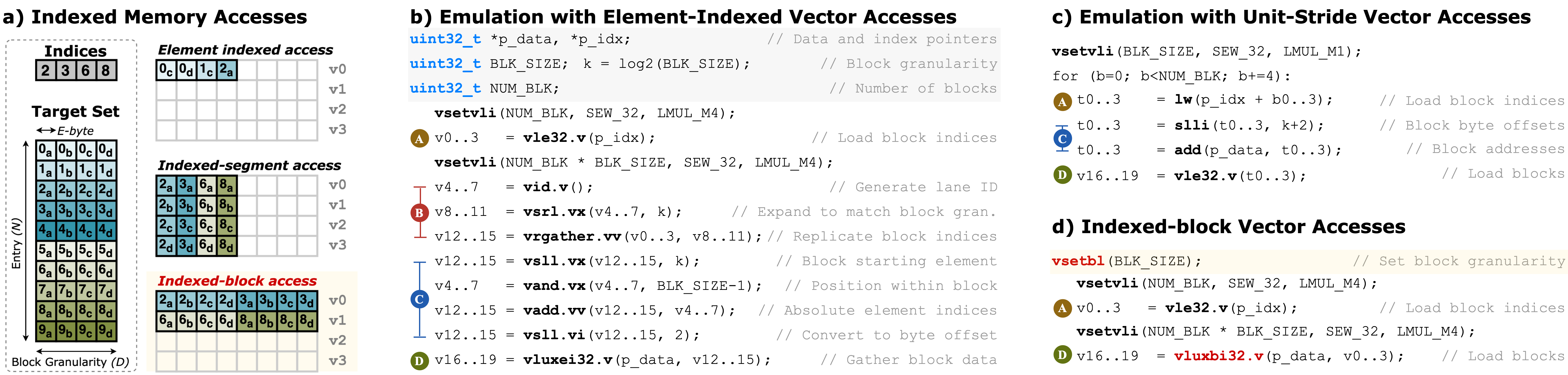}
  \vspace{-1.5em}
  \caption{Mapping indexed-block accesses onto \gls{RVV}. 
  (a) Indexed access and register layouts. 
  (b) Schematic element-indexed emulation with block-index expansion.
  (c) Schematic unit-stride emulation with per-block address generation.
  (d) Proposed indexed-block operations. The instruction sequences illustrate the required data transformations.}
  \vspace{-1em}
  \label{fig:indexed_block_scheme}
\end{figure*}

We next formalize this access pattern, as illustrated in
Fig.~\ref{fig:indexed_block_scheme}(a). Consider a target set containing $N$ entry blocks, where each block consists of $D$ elements. $\mathcal{M}(x)$ denotes the $E$-byte element stored at address $x$. Given a base address $a$ and a sequence of $K$ indices $\mathbf{i}=(i_0,\ldots,i_{K-1})$, index $i_k$ selects the block $\mathbf{b}_k$, where
\vspace{-0.2em}
\begin{equation}
    \vspace{-0.2em}
    \mathbf{b}_k =
    \left[
    \mathcal{M}\!\left(a + (i_kD+d)E\right)
    \right]_{d=0}^{D-1}.
\end{equation}

Across the $K$ indices, the selected blocks are placed consecutively in the
destination vector register group $\mathbf{y}$, as
\begin{equation}
    \mathbf{y}
    =
    \mathbf{b}_0
    \,\Vert\,
    \mathbf{b}_1
    \,\Vert\cdots\Vert\,
    \mathbf{b}_{K-1},
\end{equation}
where $\Vert$ denotes concatenation. Conventional element-wise indexed
access is the special case $D=1$; indexed-block stores perform the
corresponding reverse data movement.

\subsection{Mapping Indexed-Block Accesses onto the RVV ISA}

Existing \gls{RVV} \gls{ISA} does not directly expose the indexed-block semantics defined above. The closest primitives are indexed-segment memory operations, illustrated in Fig.~\ref{fig:indexed_block_scheme}(a). They retrieve multiple contiguous fields per index, but deinterleaves the same field from different entry blocks into separate vector register groups, producing a \gls{SoA}-style register layout. In contrast, the applications discussed above exhibit \gls{AoS}-style accesses, where the $D$ elements selected by each index form one logical payload and are consumed together. Recovering such a block-contiguous register layout from indexed-segment results therefore requires additional data rearrangement.

Software can instead emulate the desired layout using either element-indexed or repeated unit-stride operations, as shown in Fig.~\ref{fig:indexed_block_scheme}(b) and (c). We decompose both
implementations into four stages:
\circledletter[ethbronze]{A} loading block indices;
\circledletter[ethred]{B} expanding block-level indices to element-level indices;
\circledletter[ethblue]{C} materializing the byte offsets or addresses consumed by the memory operation; and
\circledletter[ethgreen]{D} transferring the selected payload.

\textbf{\textit{Element-indexed emulation}} requires all four stages. It associate each byte offset with a single data element. Each of the $K$ block indices must be expanded into $D$ element-level offsets, increasing the address representation from $K$ to $KD$ entries. This expansion requires additional instructions and temporary register state while obscuring intra-block contiguity.

\textbf{\textit{Unit-stride emulation}} avoids index expansion by preserving the contiguous transfer within each block, but resolves blocks independently. Each selected block therefore requires scalar index-to-address generation and a separate vector memory instruction. For short blocks, these per-block costs are poorly amortized and each operation uses only a fraction of the available vector length.

Element-indexed accesses therefore expose inter-block indirection but not intra-block contiguity, whereas unit-stride accesses exploit intra-block contiguity but not inter-block indirection. Neither directly exploits both properties for efficient access to the vector memory system.
\section{Indexed-Block Memory Operations}
\label{sec:isa}

We extend \gls{RVV} with indexed-block load and store operations that consume block indices directly and transfer contiguous payloads between memory and consecutive regions of a vector register group.

\subsection{ISA Semantics}
\label{sec:isa:semantics}

As in conventional indexed \gls{RVV} memory operations, \texttt{rs1} provides the scalar base address and \texttt{vs2} supplies the index vector. The element size $E$ is determined by \texttt{SEW}, while \texttt{vl} specifies the total number of data elements transferred. We introduce a block-length state, \texttt{bl}, that specifies the number of elements $D$ associated with each index. Indexed-block operations require $\texttt{vl}=KD$ for some integer $K$ and therefore consume exactly $K$ block indices.

Unlike the conventional indexed operations, where each element of \texttt{vs2} is interpreted as a \textit{byte offset}, indexed-block operations interpret each element of \texttt{vs2} as a \textit{block index} into the target set. 
For each transferred element $j$, we use $k=\lfloor j/ D\rfloor$ to identify its block offset and $d=j\bmod D$ to identify its position within that block. An indexed-block load performs
\vspace{-0.5em}
\begin{equation}
    \texttt{vd}[j]
    \leftarrow
    \mathcal{M}\!\left[
        \texttt{rs1}
        + \left(\texttt{vs2}[k]D+d\right)E
    \right],
    \quad 0 \le j < \texttt{vl}.
\end{equation}
and an indexed-block stores perform the reverse transfer.

\subsection{Instruction Encoding}
\label{sec:isa:enc}

\begin{table}[!t]
\vspace{-0.8em}
\caption{Encoding of the proposed indexed-block memory operations.}
\vspace{-0.8em}
\label{tab:encoding}
\centering
\footnotesize
\setlength{\tabcolsep}{2.5pt}
\renewcommand{\arraystretch}{1.08}

\begin{tabular}{@{}lccccc@{}}
\toprule
\textbf{Instruction} &
\makecell{\textbf{funct7}\\\textbf{[31:25]}} &
\makecell{\textbf{rs2}\\\textbf{[24:20]}} &
\makecell{\textbf{rs1}\\\textbf{[19:15]}} &
\makecell{\textbf{width}\\\textbf{[14:12]}} &
\makecell{\textbf{rd/rs3}\\\textbf{[11:7]}} \\
\midrule
\texttt{vlbxei<w>.v}
    & \texttt{0001100} & \texttt{vs2} & base
    & \texttt{width(<w>)} & \texttt{vd} \\

\texttt{vsbxei<w>.v}
    & \texttt{0001101} & \texttt{vs2} & base
    & \texttt{width(<w>)} & \texttt{vs3} \\
\midrule
\texttt{vsetbl}
    & \texttt{0001111} & \texttt{00000} & blen
    & \texttt{000} & \texttt{00000} \\
\bottomrule
\end{tabular}
\vspace{-2em}
\end{table}

The block length $D$ is held in the architectural state \texttt{bl} and configured through \texttt{vsetbl}, which obtains the value from a scalar register. We define indexed-block load and store instructions \texttt{vlbxei<w>.v} and \texttt{vsbxei<w>.v}, where \texttt{<w>} specifies the index element width independently of \texttt{SEW}. Table~\ref{tab:encoding} summarizes the proposed encoding in the RISC-V \texttt{custom-1} opcode space. The \texttt{width} field follows the convention of existing indexed \gls{RVV} memory operations.
\section{Architectural Characterization of Indexed-block Memory Operations}

We characterize the proposed extension through cycle-accurate RTL simulation of an open-source vector cluster~\cite{spatz}. 
We augment its VLSU with indexed-block address-generation  logic that consumes block indices directly.
For \textit{power-of-two} block lengths, block-address scaling reduce to shifts and masks. 
For \textit{non-power-of-two }block lengths, the existing \gls{VFU} multiplier scales block indices into byte offsets and forwards them to the VLSU. 
Within the VLSU, each lane maintains running block and intra-block counters using a compare--subtract recurrence logic as in modulo address generation~\cite{counter_agu}, avoiding runtime division and remainder. 
Consecutive elements are striped across the VLSU lanes, while successive blocks are transferred in block-major order through the existing datapath, leaving the external memory interface unchanged.

The baseline implementation employs a 32-bit datapath (\texttt{ELEN}) with 1024-bit vector register width (\texttt{VLEN}). Each lane provides a 32-bit/cycle VLSU port with up to eight outstanding requests. The vector processor is tightly coupled to a 256~KiB, 32-bank L1 \gls{SPM}.

\subsection{Block Granularity and Memory Bandwidth}
\label{ch:st1}

\begin{figure}[ht!]
  \vspace{-1em}
  \centering
  \includegraphics[width=\linewidth]{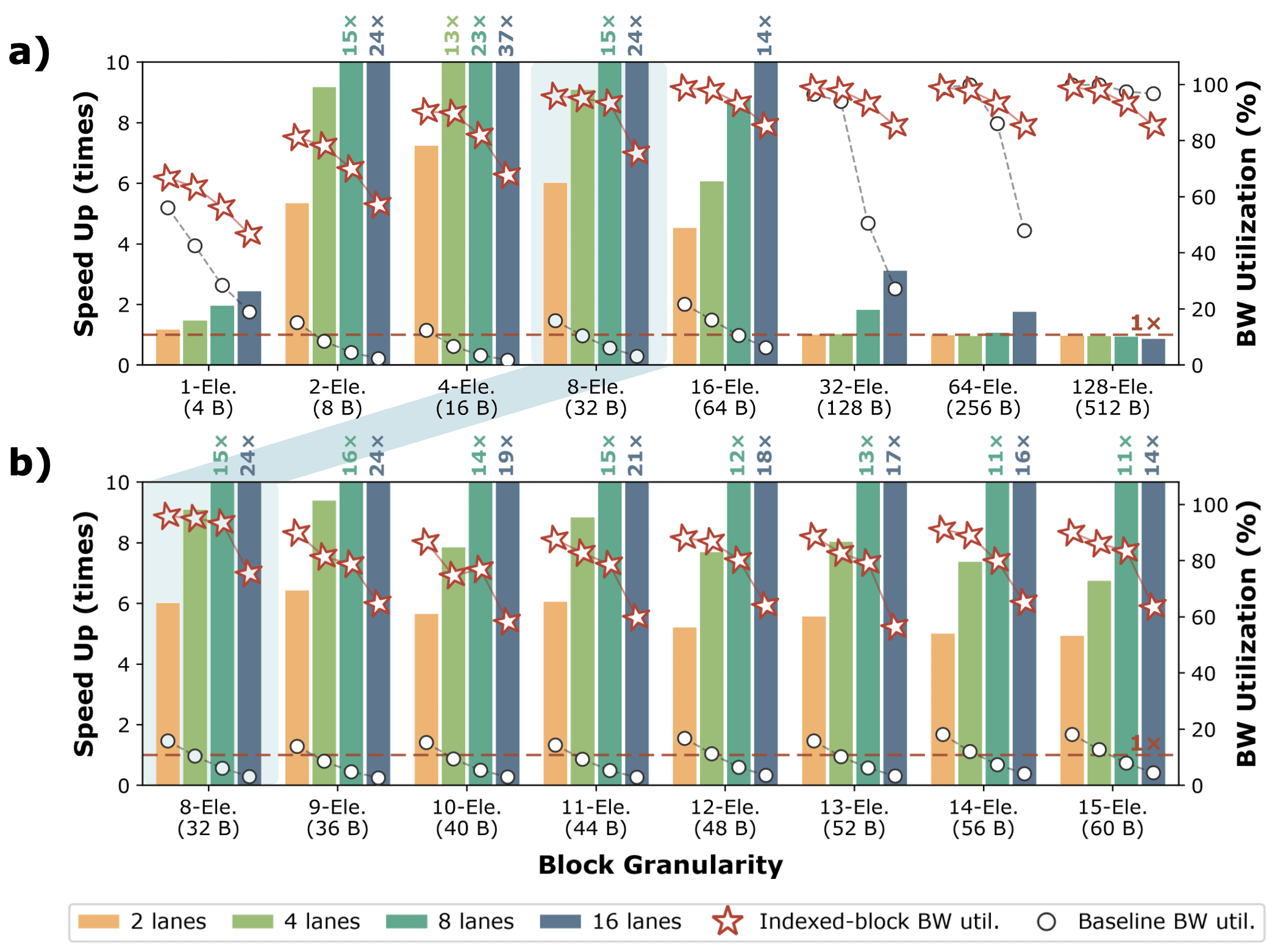}
  \vspace{-2em}
  \caption{Impact of block granularity and memory bandwidth.
  (a) Power-of-two block lengths across lane configurations.
  (b) Sensitivity to non-power-of-two block lengths.
  Bars report indexed-block speedup over the conventional \gls{RVV} baseline; markers report the corresponding bandwidth utilization.}
  \label{fig:st1}
  \vspace{-0.5em}
\end{figure}

The analysis in Sec.~\ref{sec:background} suggests that indexed-block semantics expose two structures that conventional RVV captures separately: \circled{1} contiguity within block and \circled{2} indirection across blocks. We characterize their impact using a synthetic kernel that retrieves fixed-size records from a target set residing in L1 \gls{SPM} and materialize them in the \gls{VRF} in block-major order. The target set contains 256 records, each comprising $D$ consecutive 32-bit elements, while an 8-bit index stream selects the records to be retrieved. We sweep $D$ from 1 to 128 elements, while fixing each run to a 64~KiB payload. For each $D$, we scale the cluster from 2 to 16 lanes, providing 8--64~B/cycle of peak \gls{VLSU}-to-L1 memory bandwidth. Fig.~\ref{fig:st1} reports speedup over the stronger conventional RVV implementation together with the corresponding bandwidth utilization.

The stronger conventional implementation changes with block granularity. For $D=1$--$4$, element-indexed accesses (Fig.~\ref{fig:indexed_block_scheme}b) achieve higher bandwidth utilization. In particular, the $D=1$ case omits block-index expansion operations. As blocks grow, however, the per-block address-generation cost of unit-stride accesses is increasingly amortized, whereas element-indexed accesses still require index expansion and element-level address materialization.
Consequently, unit-stride accesses (Fig.~\ref{fig:indexed_block_scheme}c) become the stronger baseline from $D=8$ onward.

At $D=1$, each index identifies only one element and there is no intra-block structure to exploit. The remaining speedup comes from consuming block indices directly in the VLSU, avoiding the software conversion to byte offsets required by conventional RVV indexed loads.
For $D=2$--$4$, the comparison against the element-indexed baseline highlights the benefit of exposing \emph{intra-block contiguity}. 
As each block index accounts for more contiguous payload, preserving the block structure therefore becomes increasingly beneficial, with the speedup rising through $D=4$, where it reaches its maximum.

From $D=8$ onward, the unit-stride baseline exploits the contiguity within each selected block. The remaining advantage therefore comes from exposing \emph{inter-block indirection}. The $D=32$ case makes this distinction particularly clear. Each record occupies exactly one 128-B vector register, where both implementations exploit the same contiguous transfer per record. With unit-stride accesses, however, software must issue a separate vector load for every record. Indexed-block execution instead supplies the indices as a vector operand and performs the address generation within the \gls{VLSU}.

The effect becomes increasingly visible as \textit{memory bandwidth} grows. At $D=32$, transferring each 128~B block requires at least 16 cycles on the 2-lane configuration, and both implementations operate close to this bound. With 16 lanes, however, the ideal transfer time falls to only 2 cycles. Indexed-block execution correspondingly drops to 2.34 cycles per block and achieves 85.3\% bandwidth utilization, whereas the unit-stride implementation remains at 6.87 cycles per block, yielding a $2.94\times$ speedup. This contrast shows that, as memory bandwidth increases, the unit-stride implementation becomes increasingly limited by per-block scalar address generation and instruction issue, while indexed-block execution continues to scale with the wider memory interface.

Figure~\ref{fig:st1}b further evaluates the impact of non-power-of-two block lengths ($D=9$--$15$). We observe that their bandwidth utilization is lower than the nearby power-of-two configurations for two reasons. First, the general path incurs fixed block-index scaling overhead before issuing the memory access. 
Second, block lengths that do not align with the lane count leave some VLSU lanes idle during the final transfer of each memory request. These effects become more pronounced as the lane count increases. Nevertheless, indexed-block execution maintains a substantial advantage over the conventional baseline across all evaluated block lengths.

\subsection{Memory Latency and Memory-Level Parallelism (MLP)}

We next characterize the impact of memory latency and available
memory-level parallelism on the proposed extension. We reuse the $D=32$ kernel from the previous experiment on the 4-lane configuration, where both implementations transfer the same contiguous 128~B block per index. We sweep the memory response
latency from 0 to 256 cycles and the number of outstanding requests supported per VLSU port from 4 to 64.

\begin{figure}[ht]
  \vspace{-1em}
  \centering
  \includegraphics[width=\linewidth]{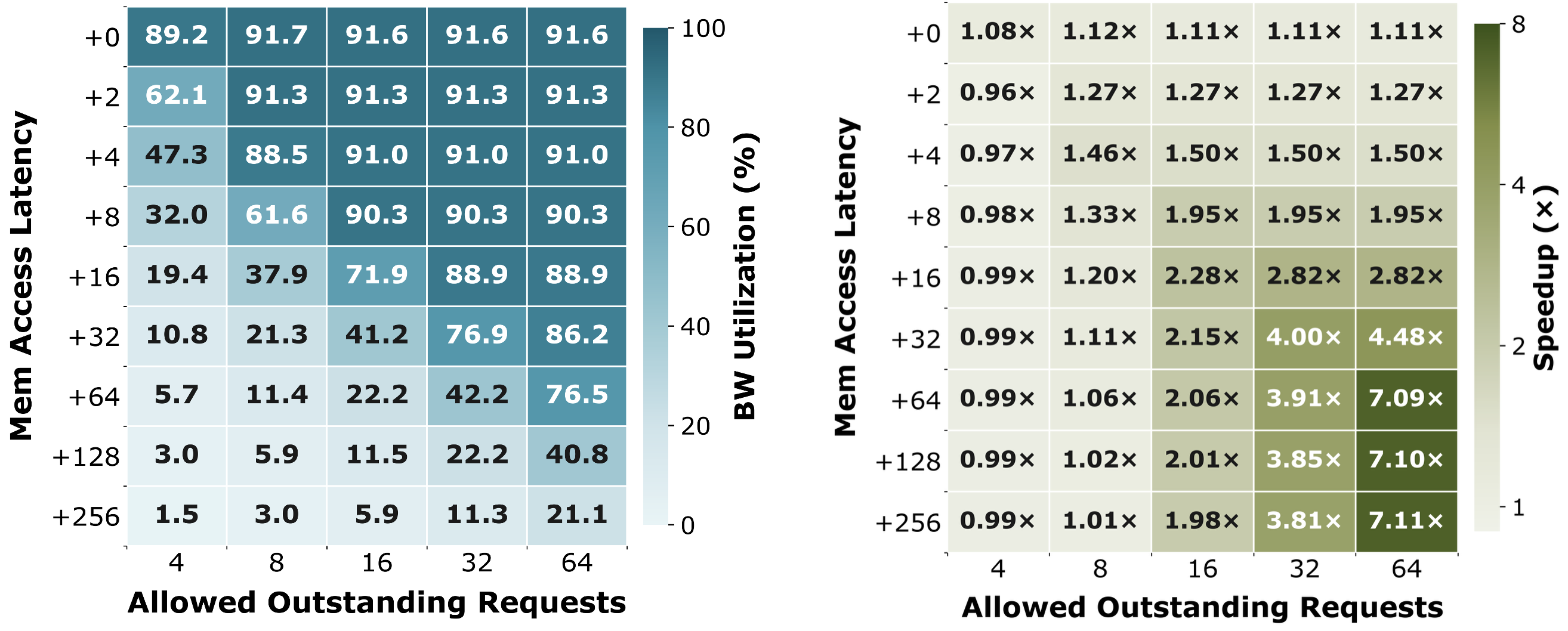}
  \vspace{-1em}
  \caption{(a) Impact of memory latency and outstanding-request capacity on indexed-block bandwidth utilization. (b) Speedup of the indexed-block access over the unit-stride realization.}
  \label{fig:st2}
  \vspace{-1.5em}
\end{figure}

Introducing indexed-block semantics does not alter the underlying memory access pattern or improve its locality. Accordingly, increasing memory latency reduces bandwidth utilization when the number of outstanding requests is insufficient to cover the longer response time. As shown in Fig.~\ref{fig:st2}a, increasing the outstanding-request capacity progressively restores bandwidth utilization, demonstrating the expected tradeoff between memory latency and available MLP.

As shown in Fig.~\ref{fig:st2}b, the unit-stride realization is more sensitive to this latency increase. We use a four-way-unrolled, software-pipelined implementation that issues multiple scalar index loads ahead of the corresponding vector loads and prefetches indices for the next iteration. Nevertheless, each block address ultimately depends on a scalar index value before its vector load can be issued, limiting the number of independent block requests that can be exposed as latency grows.
Indexed-block execution instead loads a sequence of indices through vector accesses, amortizing index-transfer overhead and allowing the VLSU to make more effective use of additional outstanding-request capacity.

\section{Experiment Setup and Results}
\definecolor{clgray}{gray}{0.94}

\newcommand{\gran}[2]{%
  \makecell[c]{%
    {\boldmath $#1$}\\
    $#2$
  }%
}

\newcolumntype{Q}{>{\raggedright\arraybackslash}p{0.8cm}}  
\newcolumntype{K}{>{\raggedright\arraybackslash}p{1.9cm}}  
\newcolumntype{H}{>{\raggedright\arraybackslash}p{0.95cm}} 

\newcommand{\grayrow}{\rowcolor{clgray}}

\begin{table*}[t]
\centering
\scriptsize

\renewcommand{\arraystretch}{1.14}
\setlength{\tabcolsep}{1.8pt}
\setlength{\extrarowheight}{0.6pt}
\vspace{-3em}
\begin{threeparttable}

\caption{Benchmark results on Spatz and Ara.}
\vspace{-1em}
\label{tab:benchmarks}

\begin{tabular}{@{}QKHccccccccccccc@{}}

\toprule

\multirow[c]{2}{*}[-4pt]{%
  \makebox[0.8cm][c]{\textbf{Domain}}
} &
\multirow[c]{2}{*}[-4pt]{%
  \makebox[1.9cm][c]{\textbf{Kernel}}
} &
\multirow[c]{2}{*}[-4pt]{%
  \makebox[0.95cm][c]{\textbf{Arch.}}
} &
\multirow[c]{2}{*}[-4pt]{%
  \makecell[c]{%
    \textbf{Indexed}\\
    \textbf{Access}
  }
} &
\multirow[c]{2}{*}[-4pt]{%
  \makecell[c]{%
    \textbf{Gran.}\\
    $(D{\times}E)$
  }
} &
\multirow[c]{2}{*}[-4pt]{%
  \makecell[c]{%
    \textbf{Tgt. Set}\\
    \textbf{Footprint}
  }
} &
\multirow[c]{2}{*}[-4pt]{%
  \makecell[c]{%
    \textbf{Arithmetic}\\
    \textbf{Intensity}\tnote{a}\\
    \text{[OP/B]}
  }
} &
\multirow[c]{2}{*}[-4pt]{%
  \makecell[c]{%
    \textbf{Perf.}\\
    \textbf{Regime}
  }
} &
\multicolumn{3}{c}{\textbf{Baseline}} &
\multicolumn{5}{c}{\textbf{Ours}}
\\

\cmidrule(lr){9-11}
\cmidrule(l){12-16}

& & & & & & & &

\makecell[c]{%
  \textbf{Eff. BW}\tnote{b}\\
  \text{[GiB/s]}
} &

\makecell[c]{%
  \textbf{Perf.}\\
  \text{[GOp/s]}
} &

\makecell[c]{%
  \textbf{Power}\\
  \text{[mW]}
} &

\makecell[c]{%
  \textbf{Eff. BW}\tnote{b}\\
  \text{[GiB/s]}
} &

\makecell[c]{%
  \textbf{Perf.}\\
  \text{[GOp/s]}
} &

\makecell[c]{%
  \textbf{Power}\\
  \text{[mW]}
} &

\makecell[c]{%
  \textbf{Speedup}
} &

\makecell[c]{%
  \textbf{En.-Eff.}\\
  \textbf{Gain}
}
\\

\midrule

\grayrow
&
&
Spatz &
&
&
&
&
&
1.60 & -- & 13.4 &
12.50 & -- & 18.2 &
\textbf{7.81$\times$} & \textbf{5.75$\times$}
\\

\grayrow
\multirow{-2}{*}{DB} &
\multirow{-2}{*}{\texttt{radixpart}} &
Ara &
\multirow{-2}{*}{Store} &
\multirow{-2}{*}{%
  \gran{16\,\mathrm{B}}{(4{\times}\mathrm{INT32})}
} &
\multirow{-2}{*}{$1\,\mathrm{MiB}$} &
\multirow{-2}{*}{0} &
\multirow{-2}{*}{\textbf{Memory}} &
1.84 & -- & 21.1 &
14.46 & -- & 22.1 &
\textbf{7.86$\times$} & \textbf{7.50$\times$}
\\

\addlinespace[2pt]

&
&
Spatz &
&
&
&
&
&
1.15 & 5.24 & 27.25 &
1.50 & 6.86 & 33.76 &
\textbf{1.31$\times$} & \textbf{1.06$\times$}
\\

\multirow{-2}{*}{HPC} &
\multirow{-2}{*}{\texttt{nbforce}} &
Ara &
\multirow{-2}{*}{Load} &
\multirow{-2}{*}{%
  \gran{16\,\mathrm{B}}{(4{\times}\mathrm{FP32})}
} &
\multirow{-2}{*}{$1.45\,\mathrm{MiB}$} &
\multirow{-2}{*}{4.09} &
\multirow{-2}{*}{\textbf{Compute}} &
1.03 & 4.69 & 31.74 &
1.51 & 6.89 & 41.40 &
\textbf{1.47$\times$} & \textbf{1.13$\times$}
\\

\addlinespace[2pt]

\grayrow
&
&
Spatz &
&
&
&
&
&
1.51 & 1.22 & 17.6 &
11.24 & 9.05 & 37.6 &
\textbf{7.42$\times$} & \textbf{3.47$\times$}
\\

\grayrow
\multirow{-2}{*}{VQ} &
\multirow{-2}{*}{\texttt{vqgemv-aqlm}} &
Ara &
\multirow{-2}{*}{Load} &
\multirow{-2}{*}{%
  \gran{16\,\mathrm{B}}{(8{\times}\mathrm{FP16})}
} &
\multirow{-2}{*}{$8\,\mathrm{KiB}$} &
\multirow{-2}{*}{0.71} &
\multirow{-2}{*}{\textbf{Memory}} &
0.66 & 0.53 & 21.4 &
5.48 & 4.41 & 30.3 &
\textbf{8.32$\times$} & \textbf{5.88$\times$}
\\

\addlinespace[2pt]

&
&
Spatz &
&
&
&
&
&
1.45 & 3.51 & 17.4 &
8.88 & 21.45 & 43.9 &
\textbf{6.11$\times$} & \textbf{2.42$\times$}
\\

\multirow{-2}{*}{VQ} &
\multirow{-2}{*}{\texttt{vqgemm-aqlm}} &
Ara &
\multirow{-2}{*}{Load} &
\multirow{-2}{*}{%
  \gran{16\,\mathrm{B}}{(8{\times}\mathrm{FP16})}
} &
\multirow{-2}{*}{$8\,\mathrm{KiB}$} &
\multirow{-2}{*}{2.12} &
\multirow{-2}{*}{\textbf{Mixed}} &
0.94 & 2.28 & 29.3 &
7.57 & 18.29 & 51.3 &
\textbf{8.02$\times$} & \textbf{4.58$\times$}
\\

\addlinespace[2pt]

\grayrow
&
&
Spatz &
&
&
&
&
&
2.24 & 1.80 & 19.5 &
8.14 & 6.55 & 33.4 &
\textbf{3.63$\times$} & \textbf{2.12$\times$}
\\

\grayrow
\multirow{-2}{*}{VQ} &
\multirow{-2}{*}{\texttt{vqgemv-vptq}} &
Ara &
\multirow{-2}{*}{Load} &
\multirow{-2}{*}{%
  \gran{24\,\mathrm{B}}{(12{\times}\mathrm{FP16})}
} &
\multirow{-2}{*}{$192\,\mathrm{KiB}$} &
\multirow{-2}{*}{0.69} &
\multirow{-2}{*}{\textbf{Memory}} &
1.03 & 0.83 & 23.3 &
5.81 & 4.68 & 35.3 &
\textbf{5.64$\times$} & \textbf{3.72$\times$}
\\

\addlinespace[2pt]

&
&
Spatz &
&
&
&
&
&
1.87 & 4.51 & 19.1 &
9.31 & 22.50 & 47.7 &
\textbf{4.99$\times$} & \textbf{2.00$\times$}
\\

\multirow{-2}{*}{VQ} &
\multirow{-2}{*}{\texttt{vqgemm-vptq}} &
Ara &
\multirow{-2}{*}{Load} &
\multirow{-2}{*}{%
  \gran{24\,\mathrm{B}}{(12{\times}\mathrm{FP16})}
} &
\multirow{-2}{*}{$192\,\mathrm{KiB}$} &
\multirow{-2}{*}{2.08} &
\multirow{-2}{*}{\textbf{Mixed}} &
1.82 & 4.39 & 32.0 &
8.05 & 19.45 & 56.8 &
\textbf{4.43$\times$} & \textbf{2.50$\times$}
\\

\addlinespace[2pt]

\grayrow
&
&
Spatz &
&
&
&
&
&
0.47 & 0.49 & 16.3 &
2.65 & 2.78 & 22.7 &
\textbf{5.68$\times$} & \textbf{4.08$\times$}
\\

\grayrow
\multirow{-2}{*}{DLRM} &
\multirow{-2}{*}{\texttt{sls-int8}} &
Ara &
\multirow{-2}{*}{Load} &
\multirow{-2}{*}{%
  \gran{32\,\mathrm{B}}{(32{\times}\mathrm{INT8})}
} &
\multirow{-2}{*}{$2\,\mathrm{MiB}$} &
\multirow{-2}{*}{0.90} &
\multirow{-2}{*}{\textbf{Memory}} &
0.73 & 0.76 & 21.2 &
4.69 & 4.91 & 35.9 &
\textbf{6.46$\times$} & \textbf{3.81$\times$}
\\

\addlinespace[2pt]

&
&
Spatz &
&
&
&
&
&
2.79 & 0.73 & 21.3 &
11.12 & 2.91 & 25.8 &
\textbf{3.99$\times$} & \textbf{3.29$\times$}
\\

\multirow{-2}{*}{DLRM} &
\multirow{-2}{*}{\texttt{sls-fp32}} &
Ara &
\multirow{-2}{*}{Load} &
\multirow{-2}{*}{%
  \gran{128\,\mathrm{B}}{(32{\times}\mathrm{FP32})}
} &
\multirow{-2}{*}{$2\,\mathrm{MiB}$} &
\multirow{-2}{*}{0.23} &
\multirow{-2}{*}{\textbf{Memory}} &
5.12 & 1.34 & 29.2 &
10.39 & 2.72 & 38.9 &
\textbf{2.03$\times$} & \textbf{1.52$\times$}
\\

\addlinespace[2pt]

\grayrow
&
&
Spatz &
&
&
&
&
&
14.13 & 3.64 & 30.42 &
17.81 & 4.59 & 34.82 &
\textbf{1.26$\times$} & \textbf{1.10$\times$}
\\

\grayrow
\multirow{-2}{*}{GNN} &
\multirow{-2}{*}{\texttt{gnnagg}} &
Ara &
\multirow{-2}{*}{Load} &
\multirow{-2}{*}{%
  \gran{256\,\mathrm{B}}{(64{\times}\mathrm{FP32})}
} &
\multirow{-2}{*}{$4\,\mathrm{MiB}$} &
\multirow{-2}{*}{0.23} &
\multirow{-2}{*}{\textbf{Memory}} &
8.89 & 2.29 & 37.21 &
12.18 & 3.14 & 41.39 &
\textbf{1.37$\times$} & \textbf{1.23$\times$}
\\

\addlinespace[2pt]

&
&
Spatz &
&
&
&
&
&
10.04 & 10.78 & 35.3 &
12.25 & 13.15 & 40.2 &
\textbf{1.22$\times$} & \textbf{1.07$\times$}
\\

\multirow{-2}{*}{SA} &
\multirow{-2}{*}{\texttt{spattn}} &
Ara &
\multirow{-2}{*}{Load} &
\multirow{-2}{*}{%
  \gran{256\,\mathrm{B}}{(128{\times}\mathrm{FP16})}
} &
\multirow{-2}{*}{$4\,\mathrm{MiB}$} &
\multirow{-2}{*}{0.98} &
\multirow{-2}{*}{\textbf{Memory}} &
8.34 & 8.95 & 38.9 &
12.09 & 12.98 & 51.7 &
\textbf{1.45$\times$} & \textbf{1.09$\times$}
\\

\bottomrule
\end{tabular}

\begin{tablenotes}[flushleft]
\scriptsize
\item[a] Arithmetic intensity is defined as arithmetic operations per byte of total VLSU traffic, including index traffic.
\item[b] Effective bandwidth denotes useful indexed payload
bytes transferred through the VLSU divided by end-to-end kernel
execution time.
\end{tablenotes}
\vspace{-2em}

\end{threeparttable}
\end{table*}

\subsection{Evaluation Platform and Methodology}

We evaluate the indexed-block extension across contrasting memory organizations by integrating it into two open-source RISC-V vector engines: Spatz~\cite{spatz}, configured as a compact vector cluster with a banked cache hierarchy, and Ara~\cite{ara}, a scalable lane-based vector processor connected through a wide AXI memory interface.

\textbf{\textit{Spatz.}}
The Spatz cluster comprises a \gls{CC} tightly-coupled with a 128~KiB, 8-bank L1 data cache backed by a system-level L2 \gls{SPM} preloaded with the full working set. Benchmark data is demand-fetched through the write-back L1 cache. Spatz has 512-bit vector registers and accesses the L1 through four VLSU ports, providing 32~B/cycle of peak VLSU-to-L1 bandwidth with up to 16 outstanding memory requests. Its \gls{VAU} contains four parallel mixed-precision 64-bit FPUs.

\textbf{\textit{Ara.}}
The second platform couples a 64-bit application-class CVA6 core with a four-lane Ara vector processor~\cite{ara}. Ara has 4096-bit vector registers and accesses an 16~MiB L2 memory system through a 128-bit AXI interface, providing 16~B/cycle of peak VLSU-to-memory bandwidth with up to 32 outstanding transactions. It sustain peak arithmetic throughput of 16 and 32~FLOP/cycle for FP32 and FP16, respectively.

\subsection{Physical Implementation}
We implement both extended processors in TSMC 7~nm technology using Synopsys Fusion Compiler 2025.06 for synthesis and \gls{PnR}. Post-PnR timing and area are evaluated against the corresponding unmodified processor baselines. Power analysis is performed  under typical operating conditions (TT, 0.80~V, 25\,$^\circ$C) using Synopsys PrimeTime 2022.03, with switching activity extracted from post-layout gate-level simulations in QuestaSim 2025.03. We report the power consumption of the vector processor with a component-level breakdown across the VFU, VLSU, and VRF.

The indexed-block extension adds \SI{45.2}{\kilo\gateequivalent} to Spatz and \SI{49.7}{\kilo\gateequivalent} to Ara, corresponding to vector-unit area overheads of \SI{3.96}{\percent} and \SI{2.40}{\percent}, respectively. The added address-generation and control logic requires no additional data buffering. Both extended designs meet the same \SI{1}{\giga\hertz} target frequency 
without introducing a new critical timing path.

\subsection{Kernel Benchmark Setups}

Table~\ref{tab:benchmarks} summarizes the benchmark suite, spanning six application domains and indexed payloads from 16~B to 256~B. The kernels cover different degrees of data reuse and exercise both indexed-block loads and stores. Each is implemented using the proposed extension and an optimized conventional \gls{RVV} realization that produces the same data layout and numerical result. The benchmark table is ordered by increasing indexed payload granularity to facilitate comparison across block sizes.

\textbf{\textit{Vector-quantized LLM inference.}} \texttt{vqgemv} and \texttt{vqgemm} fuse vector-quantized weight decoding with matrix--vector and matrix--matrix multiplication, respectively. We evaluate AQLM~\cite{aqlm} and VPTQ~\cite{vptq} codebook organizations, covering 16~B and 24~B codewords. For \texttt{vqgemm}, each decoded weight vector is reused across 4 activation rows by explicit loop-unrolling to expose arithmetic reuse beyond the indexed lookup.

\textbf{\textit{Indexed vector aggregation.}}
\texttt{sls-int8} and \texttt{sls-fp32} implement SparseLengthsSum embedding
aggregation at two row granularities. \texttt{gnnagg} implements pull-based
GraphSAGE neighbor aggregation with a sampling fan-out of 25, while \texttt{spattn} performs top-$K$ sparse-attention value aggregation using query-dependent token indices. We follow the query-aware selection scheme of Quest~\cite{quest} with a page-size-one KV organization based on FlashInfer~\cite{sparse_att_2}.

\textbf{\textit{Scientific computing and data processing.}}
\texttt{nbforce} implements short-range molecular-dynamics interactions using the cluster-based neighbor-list organization of GROMACS~\cite{gromacs}, where each index retrieves the state of a neighboring particle cluster.
\texttt{radixpart} exercises indexed-block store by implementing the write phase of radix partitioning, where a histogram and prefix sum determine partition destinations and fixed 16~B records are scattered to their indexed slots~\cite{db_0}.

\subsection{Performance and Power Analysis}

For memory-bound kernels, the performance gains broadly follow the block-granularity trend established in Sec.~\ref{ch:st1}.
Smaller indexed payloads leave conventional \gls{RVV} with proportionally more address-generation and instruction overhead, whereas larger blocks amortize these costs over more useful data. 
On Ara, \texttt{vqgemv-aqlm} with 16~B codewords improves by $8.32\times$, while \texttt{sls-int8} with 32~B rows improves by $6.46\times$. At 128~B, \texttt{sls-fp32} reaches $2.03\times$; at 256~B, \texttt{gnnagg} and \texttt{spattn} reach $1.37\times$ and $1.45\times$, respectively. At these larger granularities, a unit-stride baseline already transfers each selected payload efficiently, leaving only the per-block indirection and instruction overhead for the extension to remove. Spatz exhibits the same overall trend, from $7.42\times$ at 16~B to $1.22$--$1.26\times$ at 256~B.

The VQ-GEMM kernels show that these memory-side gains can translate into substantially higher arithmetic throughput. With conventional \gls{RVV}, the codebook reconstruction remains expensive enough to lie on the software critical path. \texttt{vqgemm-aqlm} sustains only 3.51~GFLOP/s on Spatz and 2.28~GFLOP/s on Ara.
Indexed-block accesses reduce the decode-side data-movement overhead, allowing reconstructed weights to feed the arithmetic pipeline more effectively. Consequently, \texttt{vqgemm-aqlm} reaches 21.45~GFLOP/s on Spatz and 18.29~GFLOP/s on Ara, corresponding to $6.11\times$ and $8.02\times$ speedups. The VPTQ variant shows the same behavior, reaching $4.99\times$ and $4.43\times$, respectively.

When indexed data movement accounts for only a small fraction of execution, the end-to-end benefit is correspondingly smaller. In \texttt{nbforce}, each neighbor-block fetch is followed by the non-bonded force evaluation across the interacting particle clusters, so arithmetic dominates execution.
Accelerating the indexed gather therefore affects only a limited portion of the kernel, yielding $1.31\times$ on Spatz and $1.47\times$ on Ara, consistent with the bound imposed by Amdahl's law.

\begin{figure}[ht!]
  \vspace{-1em}
  \centering
  \includegraphics[width=\linewidth]{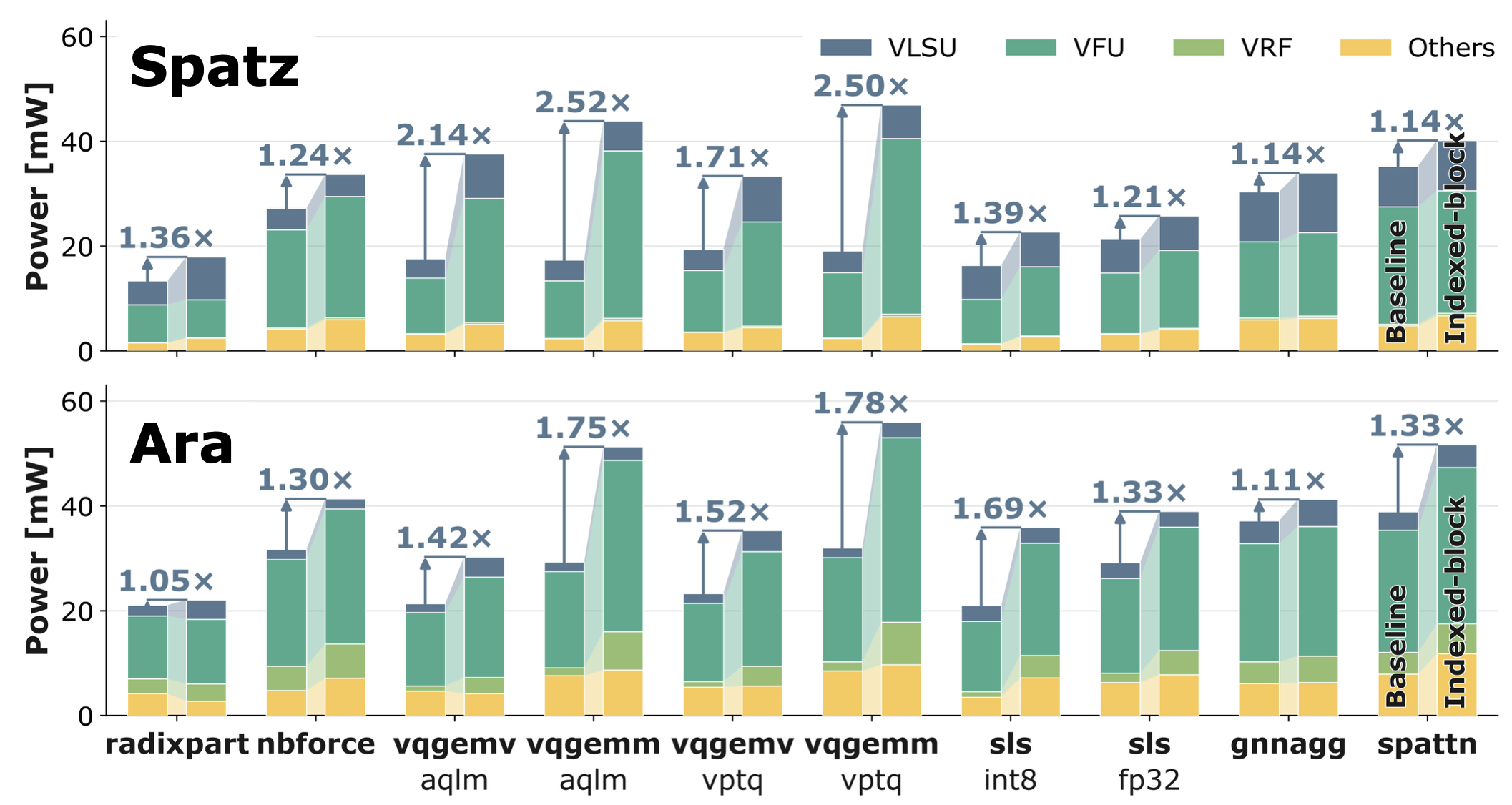}
  \vspace{-2em}
  \caption{Vector processing unit power breakdown across the benchmark suite for the baseline and indexed-block implementations.}
  \label{fig:power}
  \vspace{-0.5em}
\end{figure}

Fig.~\ref{fig:power} reports the vector processing unit power breakdown for the benchmark suite. Indexed-block execution generally increases instantaneous power consumption by removing the memory-access bottleneck, which allows more of the vector datapath to remain active. 
Importantly, this increase is not dominated by the added VLSU functionality. For instance, for \texttt{vqgemm-aqlm} on Spatz, total power increases from 17.4 to 43.9~mW, while 20.95~mW, corresponding to 79.1\% of this increment, comes from increased VFU activity and only 1.70~mW from the VLSU. Ara exhibits similar behavior. These results indicate that the improved memory-side efficiency primarily translates into greater activity in the downstream arithmetic datapath.

Despite the increase in instantaneous power, the substantially shorter execution time improves overall energy efficiency. As shown in Table~\ref{tab:benchmarks}, \texttt{vqgemm-aqlm} improves energy efficiency by $2.42\times$ on Spatz and $4.58\times$ on Ara, as its $6.11\times$ and $8.02\times$ performance gains substantially exceed the corresponding power increase. 
The effect is even stronger for the memory-dominated \texttt{radixpart}, which reaches $5.75\times$ and $7.50\times$ higher energy efficiency on Spatz and Ara, respectively. In contrast, the compute-dominated \texttt{nbforce} remains close to the baseline, consistent with its comparatively limited performance gain.

\section{Conclusion}

Indexed-block memory operations enable efficient indexed access to blocks of payload by exploiting both intra-block contiguity and inter-block indirection.
Across representative indexed-block workloads, the proposed extension
achieves up to $8.32\times$ kernel speedup and $7.50\times$ energy-efficiency improvement with localized \gls{VLSU} modifications.
We demonstrate that exposing indexed-block semantics directly in a conventional vector ISA can substantially improve the efficiency of irregular data movement without requiring specialized register state or memory interfaces.
Future work will extend the analysis to end-to-end applications, larger datasets, and more complex memory-hierarchy effects.

\bibliographystyle{IEEEtran}
\bibliography{references}

\end{document}